\documentclass[letterpaper,twocolumn,10pt]{article}
\PassOptionsToPackage{hyphens}{url}
\usepackage{usenix2019_v3}

\pdftrailerid{}
\hypersetup{pdfcreator={},pdfproducer={}}

\usepackage{amsmath,amssymb,amsfonts}
\usepackage{graphicx}
\usepackage{textcomp}
\usepackage{algorithm}
\usepackage{algpseudocode}
\usepackage{booktabs}
\usepackage{multirow}
\usepackage{tikz}
\usetikzlibrary{patterns,decorations.pathreplacing}
\usepackage{xspace}
\usepackage{array}
\usepackage[normalem]{ulem}
\usepackage{etoolbox}
\usepackage{placeins}
\usepackage{subfig}
\usepackage{enumitem}
\newcommand{\proposed}{ORAS\xspace}
\newcommand{\normalmode}{\textsc{Normal}\xspace}
\newcommand{\specmode}{\textsc{Runahead}\xspace}
\newcommand{\stock}{FCFS\xspace}             
\newcommand{\frfcfs}{FH-FCFS\xspace}                   
\newcommand{\continuum}{Continuum\xspace}              
\newcommand{\nogate}{\proposed (no gate)\xspace}       
\newcommand{\alwaysdraft}{\textsc{Always-Runahead}\xspace} 
\newcommand{\fullhitadm}{full-hit admission\xspace}

\newcommand{\fullhitreqs}{full-hit requests\xspace}

\newcommand{\remove}[1]{}

\newcommand{\fig}[1]{Figure~\ref{#1}}

\newcommand{\sect}[1]{Section~\ref{#1}}
\newcommand{\tab}[1]{Table~\ref{#1}}
\newcommand{\algo}[1]{Algorithm~\ref{#1}}

\newcommand{\blackcircled}[1]{%
  \tikz[baseline=(char.base)]{
    \node[circle,fill=black,text=white,
          inner sep=1pt] (char) {\scriptsize #1};
  }%
}
\newcommand{\circled}[1]{\tikz[baseline=(char.base)]{
  \node[shape=circle,draw,inner sep=1pt] (char) {#1};}}
\robustify{\circled}

\title{\Large \bf \proposed: Opportunistic Runahead for Memory-Constrained Agent Serving}
\author{%
  \begin{tabular}[t]{@{}c@{\hspace{0.75em}}c@{\hspace{0.75em}}c@{\hspace{0.75em}}c@{}}
    {\rm Eunyeong Cho} & {\rm Jinha Chung} & {\rm Jehyeon Bang} & {\rm Minsoo Rhu} \\
    {\rm KAIST} & {\rm KAIST} & {\rm KAIST} & {\rm KAIST} \\
    {\rm eunyeong.cho@kaist.ac.kr} & {\rm jinha.chung@kaist.ac.kr} & {\rm jehyeon.bang@kaist.ac.kr} & {\rm mrhu@kaist.ac.kr}
  \end{tabular}%
}

\begin{document}
\date{}
\maketitle
\ifdefined\cameraready
\pagestyle{empty}
\thispagestyle{empty}
\fi

\begin{abstract}
LLM agents solve a task over many turns, and each turn's request must wait whenever GPU memory cannot hold the task's large key-value (KV) cache. Yet while requests wait, first-come-first-served admission can leave a substantial part of GPU memory unused, and this memory often still holds the prefix KV cache that a waiting request needs. We present \proposed, an agent serving system that opportunistically exploits both resources to let requests make progress instead of waiting. \proposed lets a request bypass earlier requests when its prefix KV cache remains fully resident. Otherwise, the request can run ahead with speculative decoding while it waits, drafting tokens with a partial KV cache on the GPU and periodically verifying them against the full KV cache in CPU memory. \proposed keeps drafts accurate by preferentially retaining the KV cache on which attention concentrates, and verifies draft tokens by fetching the missing KV cache layer by layer over a high-bandwidth CPU--GPU interconnect. On an NVIDIA GH200, \proposed reduces the average task completion time by up to {2.73}$\times$ for Seed-OSS-36B on SWE-bench Lite and by up to {1.23}$\times$ for K2-Horizon-7B on BrowseComp-Plus compared with vLLM with LMCache.
\end{abstract}

\section{Introduction}
\label{sect:introduction}

\begin{figure}[t]
\centering
\includegraphics[width=0.95\columnwidth]{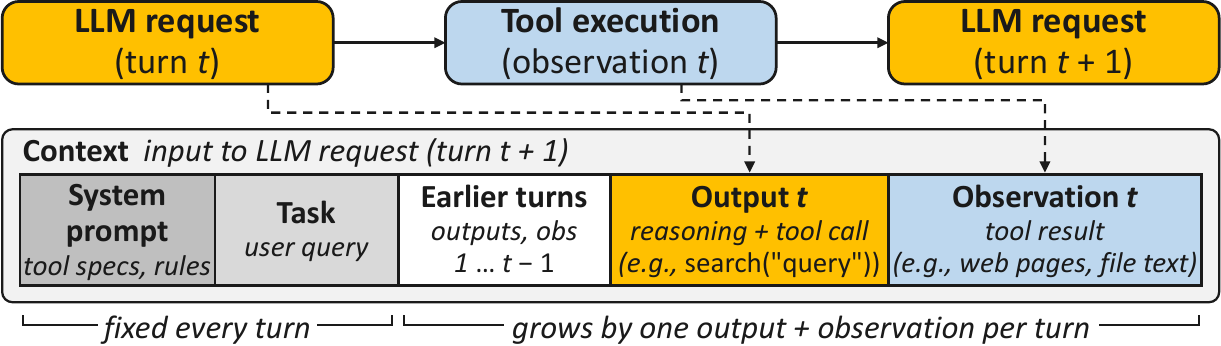}
\caption{An example of consecutive turns connected by tool execution. The LLM request in turn $t+1$ includes the preceding context, the latest LLM output, and the tool result. The context consists of system prompt, task, output, and observation segments.}
\label{fig:bg_agent}
\end{figure}

Large language models (LLMs) are increasingly used as AI agents, which solve a \emph{task} by interacting with an external environment over many \emph{turns} rather than by answering a single prompt~\cite{react, sweagent}. For example, a coding agent resolves a GitHub issue by repeatedly reading files, editing code, and running tests~\cite{swe, openhands, claudecode}, and a research agent searches for and reads documents~\cite{openai_deepresearch, gemini_deepresearch}. In each turn, the agent sends an LLM \emph{request} containing the task context to a serving system. The LLM either returns a final answer or generates a tool call, such as a shell command or a search query, whose result the agent appends to the context for the next turn (\fig{fig:bg_agent}).

As a task progresses, LLM outputs and tool results accumulate in its context, which can grow to hundreds of thousands of tokens~\cite{agentx}, and the corresponding key-value (KV) cache consumes substantial GPU memory. Because each turn extends the same context, its request can reuse the KV cache of the preceding context as its \emph{prefix KV cache}. Recent agent serving systems~\cite{continuum, thunderagent} exploit this reuse by coordinating KV cache retention and request scheduling across turns, which reduces KV cache evictions and the cost of restoration.

Despite these advances, large agent KV caches limit the throughput benefits of batching~\cite{vllm,orca}. Between consecutive requests of a task, the agent executes a tool call, during which the serving system must either retain or release the task's KV cache. Retaining the KV cache occupies GPU memory that other requests could use, limiting the batch size. Releasing it frees that memory, but the LLM request for the task's next turn (the \emph{next-turn request}) may have to wait until enough GPU memory frees up for its large KV cache, and such delays accumulate across turns. We examine GPU memory use while requests wait and make three key observations (\sect{sect:motivation}).
\begin{itemize}[topsep=1.5pt,itemsep=1.5pt,parsep=0pt,leftmargin=1.2em]
    \item \textbf{Resource underutilization.} Under first-come-first-served (FCFS) admission~\cite{vllm}, when the earliest request awaiting admission cannot fit its large KV cache in the available GPU memory, it also blocks later requests, leaving a substantial part of the memory unused.
    \item \textbf{Fully resident prefix KV caches.} Released KV cache blocks retain their contents until overwritten~\cite{vllm_prefix_caching}, and the prefix KV cache from the preceding turn often remains fully resident when the next-turn request arrives. The request then needs additional memory only for its new input tokens and could run in unused memory instead of waiting.
    \item \textbf{Partially resident prefix KV caches.} A request whose prefix KV cache remains only partially resident can still make progress while it waits for its full KV cache to be restored. Speculative decoding enables this by drafting tokens with a partial KV cache and verifying them against the full KV cache~\cite{triforce,sparsespec,magicdec}.
\end{itemize}

Building on these observations, we propose \proposed{} (\textbf{O}pportunistic \textbf{R}unahead for \textbf{A}gent \textbf{S}erving), a system that lets requests make progress using their GPU-resident prefix KV caches and the available GPU memory. Through \emph{\fullhitadm}, \proposed lets a request bypass earlier requests when its prefix KV cache remains fully resident and GPU memory is available for its new input tokens. Requests that cannot execute with their full KV caches may instead enter \specmode mode and \emph{run ahead} through \emph{partial-KV speculative decoding}: drafting uses only the GPU-resident part of a request's KV cache, and verification checks the draft tokens against the full KV cache, which \proposed backs up in CPU memory at the end of each turn. This resembles runahead execution in processors, which enters a runahead mode during a long-latency cache miss and continues to execute instructions speculatively instead of stalling~\cite{runahead}. Unlike runahead execution, which discards its speculative results, \proposed retains every draft token that verification accepts. For accurate drafting, \proposed prioritizes keeping in GPU memory the KV cache of context segments selected based on the attention patterns of agent workloads.
\proposed exploits the high CPU--GPU bandwidth enabled by a technology trend in AI servers: superchips with NVLink-C2C~\cite{gh200, gb200_nvl72, gb300_nvl72} make CPU memory reachable at hundreds of GB/s. This bandwidth alone, however, does not eliminate waiting: a faster link only shortens restoration, which still requires GPU memory for the full KV cache, so requests still wait when that memory is unavailable, as the baselines show on the same GH200 (\sect{sect:eval_breakdown}). \proposed therefore uses the link not to restore KV caches faster but to read the missing prefix KV cache in place for verification, layer by layer and once per speculation round. On slower PCIe links, its speculation gate lets a request run ahead only when the expected benefit outweighs the cost.

Overall, this paper makes the following contributions.
\begin{itemize}[topsep=1.5pt,itemsep=1.5pt,parsep=0pt,leftmargin=1.2em]
\item We characterize GPU resource underutilization in agent serving and identify how waiting requests can make progress using resident prefix KV caches (\sect{sect:motivation}).
\item We design \proposed, which combines \fullhitadm with opportunistic runahead through partial-KV speculative decoding and schedules requests between \normalmode and \specmode modes by KV cache residency, memory availability, and execution cost (\sect{sect:design}).
\item We implement \proposed on vLLM~\cite{vllm} and LMCache~\cite{lmcache} and evaluate it on an NVIDIA GH200 with two models on coding and deep research benchmarks~\cite{swe, browsecompplus} (\sect{sect:evaluation}). \proposed reduces average task completion time by up to {2.73}$\times$ and {1.23}$\times$, respectively, over vLLM with LMCache and by up to {2.52}$\times$ and {1.29}$\times$ over Continuum~\cite{continuum}.

\end{itemize}

\section{Background}
\label{sect:background}

\subsection{Agentic Workloads}
\label{sect:bg_agent}

At each \emph{turn} of an agent \emph{task}, the \emph{agent framework}~\cite{langchain, sweagent} submits an LLM \emph{request} containing the current task context, executes the tool call that the LLM generates, and typically appends the LLM output and tool result to the context for the next-turn request (\fig{fig:bg_agent}), until the agent produces a final answer or hits an execution limit.

An agent context typically consists of \emph{segments} of consecutive tokens. It generally begins with a \emph{system prompt segment}, which provides instructions and may describe available tools, and a \emph{task segment}, which contains the user's problem. Each turn's LLM output, which may contain reasoning, a tool call, or a final answer, forms an \emph{output segment}, and each tool result forms the next \emph{observation segment}.

\subsection{LLM Inference and Scheduling}
\label{sect:bg_llm}

LLM inference consists of two phases: \emph{prefill} and \emph{decoding}. Prefill processes the input tokens to generate the first output token and stores their key and value vectors in a \emph{KV cache}. During decoding, each request generates one output token per \emph{decoding step}, reusing and extending the KV cache. While prefill is typically compute-bound, decoding is often memory-bandwidth-bound at small batch sizes. Batching multiple requests therefore improves decoding efficiency by amortizing model-weight reads~\cite{nanoflow}, but the requests' KV caches limit the batch size. At each scheduling step, the serving system decides which requests to admit into the next batch. LLM serving systems commonly admit requests in FCFS order~\cite{vllm,orca}, so if the earliest request awaiting admission, the \emph{head-of-line (HoL) request}, needs more KV cache than is available, later requests must also wait (\emph{HoL blocking}).

\subsection{KV Cache Management}
\label{sect:bg_kv}

The KV caches of concurrent requests grow as decoding proceeds and share a limited GPU memory budget, which serving engines such as vLLM manage through a \emph{KV cache pool} of fixed-size KV cache blocks, each storing the KV cache of a fixed number of consecutive tokens~\cite{vllm}. The blocks need not be contiguous in GPU memory and are allocated on demand. When a request completes, its blocks are released as \emph{free blocks} for other requests. With \emph{prefix caching}, however, a free block retains its contents until another request overwrites it, so a later request can still reuse them.

Requests that begin with identical initial input tokens share a \emph{prefix} whose KV cache (the \emph{prefix KV cache}) can be reused across requests~\cite{vllm,sglang}. When a new request arrives, the engine finds the longest matching cached prefix (a \emph{prefix cache hit}) and runs prefill only on the remaining suffix. Prefix reuse is particularly common in agent serving, where each request extends the context from the preceding turn. Before the next-turn request arrives, however, other requests can overwrite the blocks that the preceding turn's request released, while keeping the blocks allocated reduces the GPU memory available to other requests. \emph{Offloading} preserves a copy of the KV cache in CPU memory, so the engine can release the corresponding blocks on the GPU and later \emph{restore} the KV cache from CPU memory instead of having to \emph{recompute} it~\cite{vllm, lmcache}.

\subsection{High-Bandwidth CPU--GPU Interconnects}
\label{sect:bg_interconnect}

The time needed to restore an offloaded KV cache depends on the CPU--GPU transfer bandwidth, which recent AI servers raise well beyond PCIe. On the NVIDIA GH200, NVLink-C2C provides up to 450~GB/s per direction, about seven times the peak bandwidth of PCIe~5.0~x16~\cite{gh200}. NVLink-C2C also connects the CPUs and GPUs of GB200 and GB300 NVL72 systems~\cite{gb200_nvl72,gb300_nvl72,blackwell_ultra}, and the Vera Rubin Superchip delivers 1.8~TB/s of aggregate NVLink-C2C bandwidth, seven times that of PCIe~6.0~\cite{vera_rubin_nvl72,vera_cpu}. {Such servers are becoming mainstream: GB300 systems account for about two-thirds of NVIDIA's Blackwell revenue~\cite{nvidia_q3fy26_call}, Azure is scaling GB300 to hundreds of thousands of GPUs~\cite{azure_gb300_production}, Vera Rubin systems have begun shipping~\cite{nvidia_q3fy27}, and NVLink Fusion extends NVLink to Intel x86 and Arm Neoverse CPUs~\cite{nvlink_fusion,nvidia_intel_nvlink,arm_nvlink_fusion}.}


\vspace{-0.7em}

\subsection{Speculative Decoding}
\label{sect:bg_specdec}

Speculative decoding accelerates autoregressive generation by verifying multiple draft tokens in parallel while preserving the LLM's output distribution~\cite{leviathan_specdec, chen_specdec}. A low-cost \emph{drafter} first proposes $m$ draft tokens. The original LLM, referred to as the \emph{target model}, then evaluates them in a single forward pass, a process called \emph{verification}, and accepts draft tokens in order until the first rejection, yielding up to $m+1$ output tokens: all accepted draft tokens and one additional token. The \emph{acceptance rate} is the fraction of draft tokens that are accepted, and the speedup depends on this rate and on the costs of drafting and verification. In \emph{self-speculative decoding}, the LLM itself generates draft tokens using a cheaper approximation of its computation, such as skipping layers~\cite{draft_verify, layerskip, kangaroo} or attending to a subset of its KV cache~\cite{triforce, sparsespec, magicdec}. With a partial KV cache, drafting reduces KV cache reads and attention computation, whereas verification uses the full KV cache.

\begin{figure}[t]
    \centering
    \includegraphics[width=0.95\columnwidth]{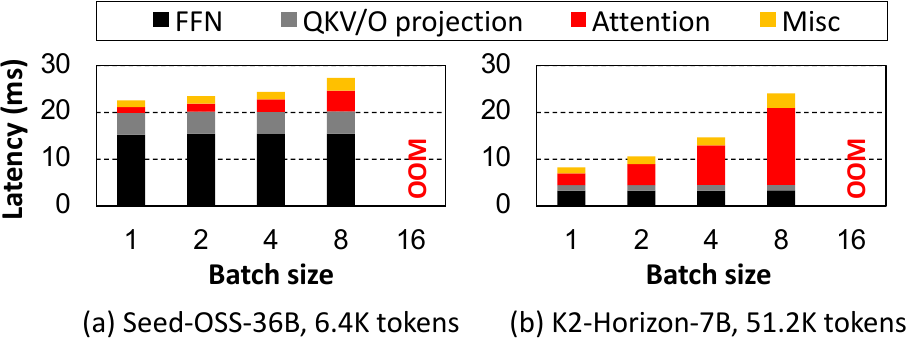}
    \caption{Breakdown of decoding step latency across batch sizes for (a) Seed-OSS-36B with 6.4K-token contexts and (b) K2-Horizon-7B with 51.2K-token contexts. Seed-OSS-36B uses shorter contexts because its larger weights leave less GPU memory for KV caches. OOM: a batch of 16 requests exceeds the GPU KV cache capacity.}
    \label{fig:ffn_latency}
\end{figure}

\section{Motivation}
\label{sect:motivation}

\subsection{Resource Underutilization}
\label{sect:motiv_resource}

To understand how batching affects decoding cost, we break down the decoding step latency of Seed-OSS-36B~\cite{seedoss} and K2-Horizon-7B~\cite{k2horizon} on GH200 (\sect{sect:eval_method}) as the batch size increases from 1 to 8 (\fig{fig:ffn_latency}). The latency of linear layers in the feed-forward network (FFN) and the query, key, value, and output (QKV/O) projections remains nearly constant across these batch sizes. Although attention latency increases with the batch size, total decoding step latency at batch size 8 is only $1.21\times$ the latency at batch size 1 for Seed-OSS-36B and $2.91\times$ for K2-Horizon-7B. Batching more requests therefore increases throughput by using linear-layer compute capacity that small batches leave unused, which has motivated prior work~\cite{orca,vllm} to pursue larger batch sizes.

\begin{figure}[t]
    \centering
    \includegraphics[width=1.0\columnwidth]{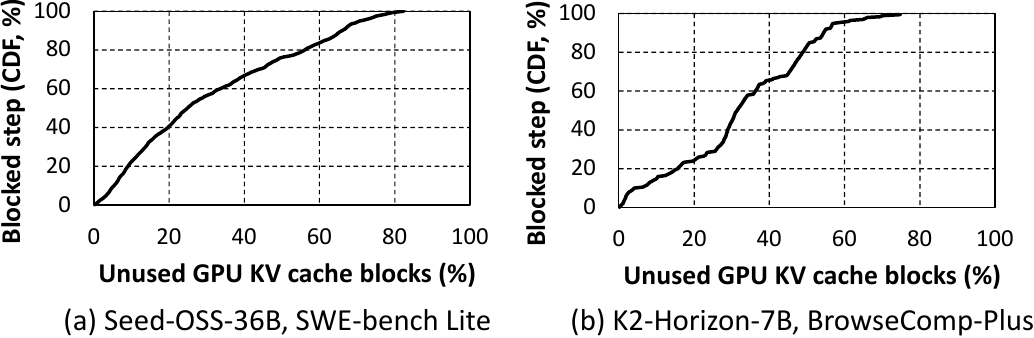}
    \caption{CDF of the fraction of unused GPU KV cache blocks during blocked steps for (a) Seed-OSS-36B on 24 SWE-bench Lite tasks (1,241 LLM requests) and (b) K2-Horizon-7B on 12 BrowseComp-Plus tasks (236 LLM requests).}
    \label{fig:memory_util}
\end{figure}

However, growing agent contexts require increasingly large KV caches that limit the batch size. Even at the context lengths in \fig{fig:ffn_latency}, a batch of 16 requests would exceed the GPU KV cache capacity in both configurations, and our workloads have far longer contexts, with medians of 24K tokens on SWE-bench Lite~\cite{swe} and 200K tokens on BrowseComp-Plus~\cite{browsecompplus}, leaving room for even fewer concurrent requests.

Although GPU memory limits the batch size, FCFS admission can leave a substantial part of it unused even when requests are waiting, because HoL blocking (\sect{sect:bg_llm}) also blocks later requests whose KV caches the remaining memory could hold. This remainder can be large, since a single agent request may need a large share of the KV cache pool. To quantify this underutilization, we serve both agent workloads with vLLM on GH200 and measure the fraction of unused GPU KV cache blocks at every scheduling step in which the HoL request cannot be admitted (\emph{blocked steps}). As shown in \fig{fig:memory_util}, at least 20\% of the blocks remain unused in 59\% and 76\% of the blocked steps for Seed-OSS-36B and K2-Horizon-7B, respectively, and unused blocks can stay unavailable to later requests for as long as the HoL request blocks admission.

\subsection{Prefix Caching and Full-Hit Opportunities}
\label{sect:motiv_fullhit}

The KV cache blocks that remain unused during blocked steps may hold the KV cache of completed requests, which prefix caching keeps reusable until other requests overwrite it~\cite{vllm_prefix_caching}. A task's next-turn request can reuse the KV cache of any matching prefix still on the GPU. If none of the task's blocks has been overwritten when the request arrives, its prefix KV cache is still fully resident and can be reused without restoration, a case we call a \emph{full hit}.

\begin{figure}[t]
    \centering
    \includegraphics[width=0.95\columnwidth]{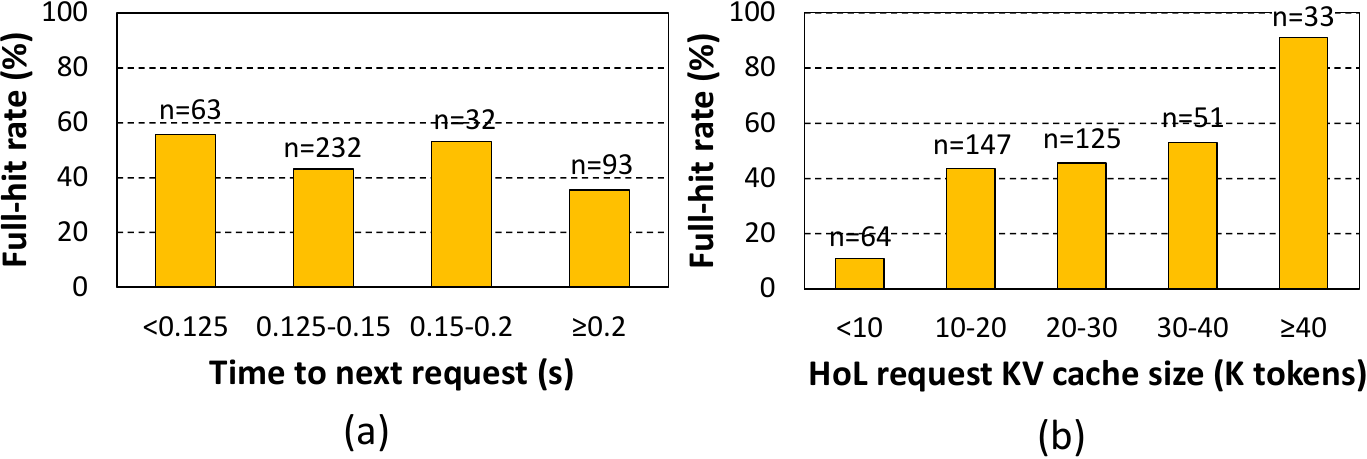}
    \caption{
    Full-hit rate of next-turn requests arriving while the HoL request is blocked (SWE-bench Lite, Seed-OSS-36B), grouped by (a) the time from a request's completion to its next-turn request's arrival and (b) the HoL request's KV cache size. $n$: requests per bin.
    }
    \label{fig:fullhit}
\end{figure}

To measure how often full hits occur under HoL blocking, we serve SWE-bench Lite tasks with Seed-OSS-36B on vLLM and examine every next-turn request arriving while the HoL request is blocked. Of these {420} next-turn requests, {44\%} are full hits, but FCFS keeps them waiting behind the HoL request. \fig{fig:fullhit} breaks down this rate by (a) the interval between the preceding request's completion and the next-turn request's arrival and (b) the HoL request's KV cache size.

\fig{fig:fullhit}(a) shows that full hits concentrate among next-turn requests arriving shortly after the preceding request completes: the full-hit rate is {55.6\%} for arrivals within 0.125~s, but only {35.5\%} for arrivals {after 0.2~s}. This pattern is consistent with longer intervals giving other
requests more opportunity to reuse the released blocks. Intervals under 0.2~s are uncommon in conventional chat serving, where users read each response and compose the next message~\cite{continuum}. In agent serving, by contrast, agents often execute short tool calls and submit the next-turn request as soon as they return, so 78\% of the 420 next-turn requests arrive within 0.2~s.

\fig{fig:fullhit}(b) shows that the full-hit rate also increases with the KV cache size of the HoL request, from 11\% below 10K tokens to 91\% at 40K tokens or more. An HoL request with a larger KV cache must wait for more free blocks, so it can remain blocked even as some GPU memory becomes available. While it is blocked, FCFS admits no later request, so released blocks are less likely to be overwritten before the next turn. \emph{Overall, the HoL blocking that leaves GPU memory unused (\sect{sect:motiv_resource}) also lets the prefix KV caches of next-turn requests remain resident there, so a full-hit request could run in that memory, needing additional blocks only for its new input.}

\subsection{Runahead Opportunities for Partial Hits}
\label{sect:motiv_specdec}

A next-turn request can also have a \emph{partial hit}, with only part of its prefix KV cache resident on the GPU. If the available GPU memory cannot hold both the rest of its prefix KV cache (the \emph{missing prefix KV cache}) and the KV cache for the new input, the request must wait for restoration before it can decode with its full KV cache. We ask whether it can make progress with its partially resident KV cache while waiting.

Prior work has used \emph{partial-KV speculative decoding} (\sect{sect:bg_specdec}) to accelerate decoding~\cite{triforce,sparsespec,magicdec}. A partial-hit request can use this approach for a different purpose: \emph{to draft tokens while it waits.} During drafting, the GPU needs to hold only part of the request's prefix KV cache, together with the KV cache of its new input and of the tokens generated in the current turn. The waiting request can therefore join the running batch and draft alongside the requests that are already decoding. Its draft tokens are processed in the same forward passes as those requests, so they use the linear-layer compute capacity that small batches leave unused (\sect{sect:motiv_resource}). Because drafting reads only part of the prefix KV cache, it also adds limited attention work to the batch.

\begin{figure}[t]
    \centering
    \includegraphics[width=0.75\columnwidth]{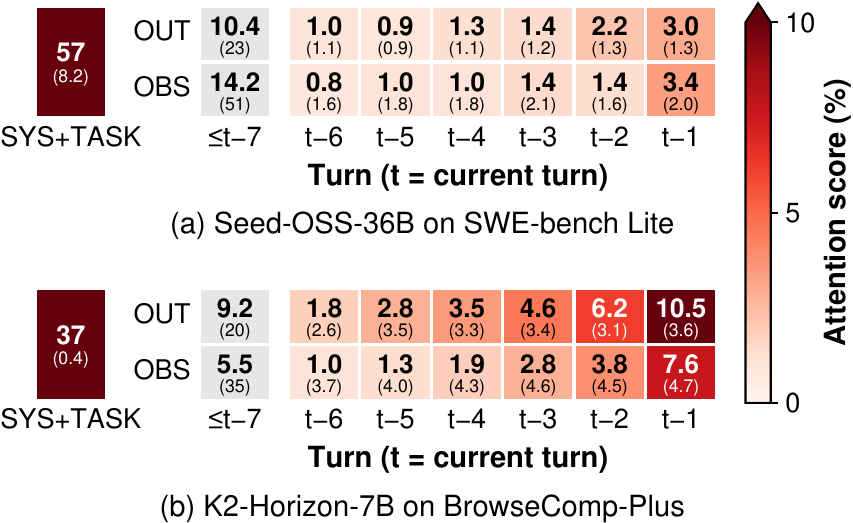}
    \caption{Attention score (\%) of each input segment for (a) Seed-OSS-36B on SWE-bench Lite and (b) K2-Horizon-7B on BrowseComp-Plus, aggregated over layers, heads, and output tokens. SYS+TASK: \emph{system prompt} and \emph{task} segments; OUT/OBS: \emph{output}{/}\emph{observation} segment of each turn. Parentheses: share of input tokens (\%). The gray column aggregates turns $\leq t-7$.}
    \label{fig:attn_score}
\end{figure}

With conventional prefix caching, however, the prefix blocks that remain on the GPU when the next turn arrives depend on which released blocks the serving system reallocates to other requests, and they are not necessarily the ones most useful for drafting. To decide which prefix KV cache blocks to retain for drafting, we examine whether attention concentrates on segments that serve particular roles in the agent context (\sect{sect:bg_agent}). \fig{fig:attn_score} shows each segment's attention score, the percentage of attention it receives from the current turn's output tokens. The system prompt and task description together have an attention score of 57\% while making up only 8.2\% of the input tokens in \fig{fig:attn_score}(a), and 37\% versus 0.4\% in \fig{fig:attn_score}(b). Among the turns shown individually, more recent outputs and observations generally have higher attention scores per input token, and in \fig{fig:attn_score}(b), outputs score higher than observations in each of these turns.

These patterns suggest selecting the KV cache to retain by segment (the system prompt, the task description, and recent segments within the reusable prefix), a policy we refer to as \emph{segment-based selection}. This policy is also compatible with existing prefix caching: because each context segment consists of consecutive tokens whose boundaries the agent framework can provide, the selected KV cache can stay in existing blocks without constructing a separate partial KV cache or computing attention scores during serving.

Unlike drafting, prefill of new input tokens (e.g., observations) and verification of draft tokens require full-context attention, for which the serving system reads the prefix blocks on the GPU and fetches the missing prefix KV cache from CPU memory. Because these steps share the running batch with requests decoding with their full KV caches, slow CPU--GPU transfers can delay those requests and offset the benefit of speculative decoding, which high-bandwidth links such as NVLink-C2C (\sect{sect:bg_interconnect}) mitigate.
{Such high bandwidth could simply restore KV caches faster, but even a fast restoration cannot begin until GPU memory frees up for the full KV cache, whereas reading CPU-resident KV caches at every decoding step lengthens every step shared with other requests (\sect{sect:eval_breakdown}). Partial-KV speculative decoding puts the bandwidth to better use: because only prefill and verification need the missing prefix KV cache, a request fetches it once per speculation round and makes progress without waiting for its full KV cache to fit in GPU memory.}

\emph{Overall, although a partial-hit request conventionally sits idle until its full prefix KV cache is restored, it can make progress by drafting with the prefix blocks retained across tool calls, which segment-based selection makes more effective, and by fetching the missing prefix KV cache over a high-bandwidth link for prefill and verification.}

\section{\proposed Design}
\label{sect:design}

\subsection{High-Level Overview}
\label{sect:design_overview}

\begin{figure}[t]
    \centering
    \includegraphics[width=1.0\columnwidth]{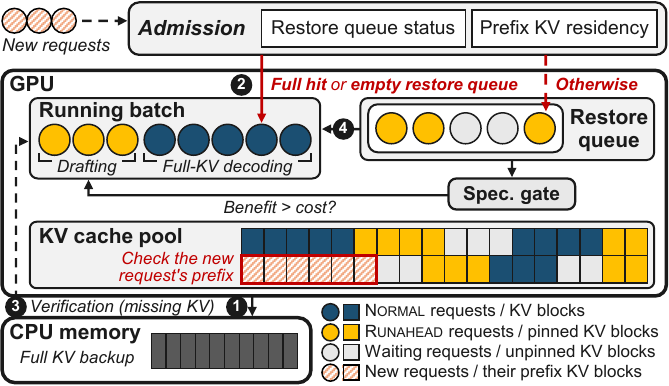}
    \caption{
    Overview of \proposed. \specmode-mode requests (yellow) draft in the running batch while remaining in the restore queue.
    }
    \label{fig:design_overview}
\end{figure}

Building on the observations in \sect{sect:motivation}, \proposed executes each request in one of two modes (\fig{fig:design_overview}). In \normalmode mode, a request runs standard decoding with its full KV cache on the GPU, whereas in \specmode mode, it runs ahead through partial-KV speculative decoding with only part of its prefix KV cache. \specmode mode operates opportunistically on leftover GPU memory and yields to \normalmode mode. Requests in either mode are \emph{running requests} and share one \emph{running batch} in the same forward pass. A request that can enter \normalmode mode on arrival joins it immediately. Otherwise, it joins a \emph{restore queue}, which holds all requests awaiting restoration of their full KV caches, either running in \specmode mode or \emph{waiting} (i.e., in neither mode).

When a request completes with a tool call, its task becomes \emph{idle}, and \proposed backs up the request's full KV cache in CPU memory (\blackcircled{1}). \proposed then releases the request's KV cache blocks but pins those needed for drafting so that they are more likely to remain on the GPU until the task's next turn (\sect{sect:design_retention}). When a request arrives (\blackcircled{2}), \proposed decides how to admit it based on whether the restore queue is empty and how much of its prefix KV cache remains on the GPU (\sect{sect:design_queue}). A full-hit request can bypass the restore queue through \fullhitadm, whereas a request in the restore queue may run in \specmode mode if a \emph{speculation gate} expects the benefit to outweigh the overhead (\sect{sect:design_gate}).

In \specmode mode, a request drafts tokens using only its pinned blocks and its current-turn KV cache (i.e., the KV cache of its new input tokens and of the tokens generated in the current turn). A \specmode-mode request periodically verifies its draft tokens against its full KV cache, fetching the missing prefix KV cache from CPU memory (\blackcircled{3}, \sect{sect:design_verify}). Once enough GPU memory is available, \proposed restores the missing prefix KV cache of the request at the head of the restore queue and moves it to \normalmode mode (\blackcircled{4}).

\begin{figure}[t]
    \centering
    \includegraphics[width=1.0\columnwidth]{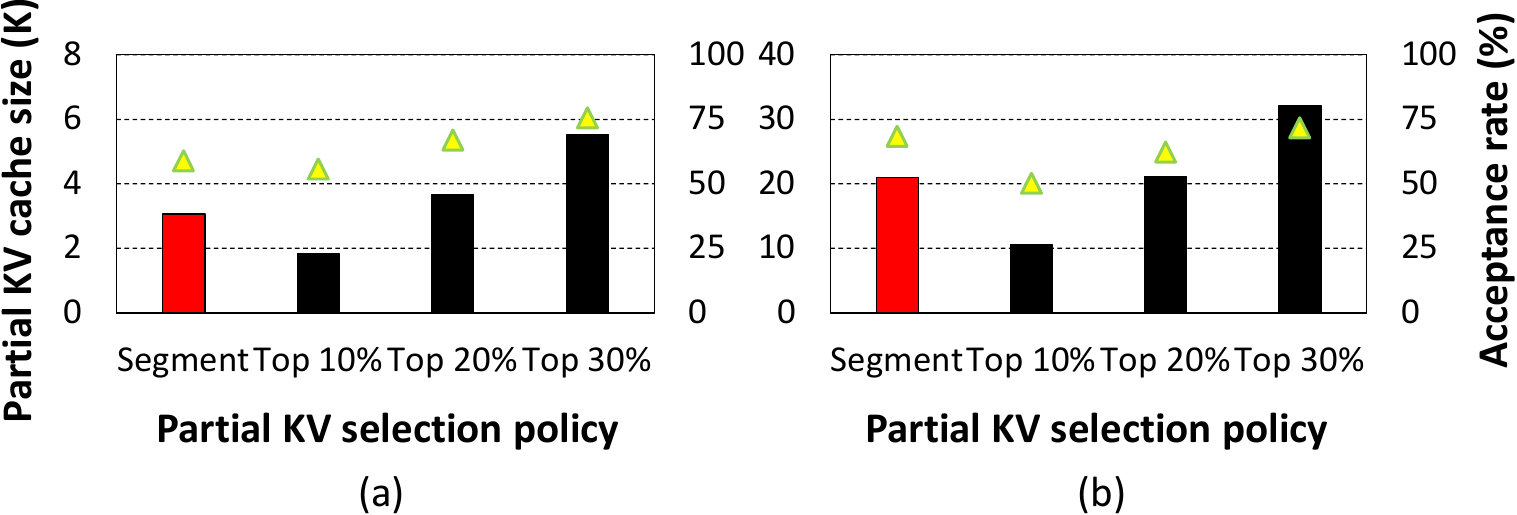}
    \caption{Partial KV cache size (bars, left axis) and acceptance rate of $m=20$ draft tokens per verification (triangles, right axis) for segment-based and top $N$\% selection for (a) Seed-OSS-36B and (b) K2-Horizon-7B. Labels follow \fig{fig:attn_score} ($t$: current turn). Segment-based selection uses SYS+TASK, OUT $t-4$ to $t-1$, and OBS $t-3$ (a) or $t-2$ (b) to $t-1$. OBS $t-1$ is new input in turn $t$, as is OUT $t-1$ for Seed-OSS-36B, whose next-turn context reconstructs the preceding output without its reasoning tokens. Partial KV cache size, averaged over drafting steps, {excludes} the current-turn KV cache.}
    \label{fig:acc_rate}
\end{figure}

\subsection{Partial-KV Retention Across Tool Calls}
\label{sect:design_retention}

To preserve the KV cache needed for partial-KV drafting without retaining the entire prefix KV cache, \proposed selects which KV cache blocks to preferentially keep in GPU memory when a request completes with a tool call. Based on the attention patterns observed in \sect{sect:motiv_specdec}, \proposed applies segment-based selection, choosing the KV cache blocks of the system prompt (SYS) and task (TASK) segments, the $R$ most recent output (OUT) segments, and the $B$ most recent observation (OBS) segments. To assess whether these segments provide enough KV cache for drafting, we compare segment-based selection with conventional \emph{top $N$\% selection}~\cite{sparsespec,triforce,vegas}, which keeps the $N$\% of the preceding turn's KV cache blocks with the highest attention scores in that turn. {Drafting uses the selected KV cache with the current-turn KV cache.} In \fig{fig:acc_rate}, segment-based selection achieves acceptance rates of 58.8\% with a partial KV cache of 3.1K tokens for Seed-OSS-36B and 68.3\% with 21.0K tokens for K2-Horizon-7B, comparable to those of top $N$\% selection at similar KV cache sizes. The selected segments therefore contain enough context for accurate drafting, so \proposed can decide which KV cache to retain from the segment boundaries alone, without computing attention scores during serving.

\begin{figure}[t]
    \centering
    \includegraphics[width=0.90\columnwidth]{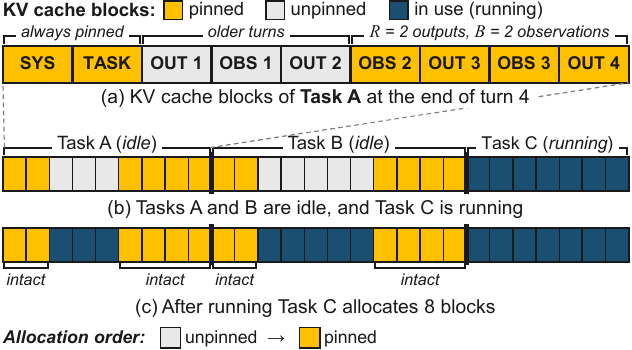}
    \caption{
    Pinned and unpinned regions. (a) At the end of turn 4 {of Task A}, \proposed pins the blocks of the system prompt and task segments and of the $R$ most recent output and $B$ most recent observation segments, shown for $R=2$ and $B=2$. (b) The pinned and unpinned regions of two idle tasks are released when their turns end and share the KV cache pool with a running request. (c) As the running request grows, it receives unpinned blocks from both idle tasks, while the pinned regions remain intact.
    }
    \label{fig:design_retention}
\end{figure}

Without control over the allocation order, the released blocks that remain resident when the next turn arrives are not necessarily those needed for drafting (\sect{sect:motiv_specdec}). \proposed therefore divides the completed request's GPU-resident KV cache blocks into a \emph{pinned region}, which contains the blocks that segment-based selection designates for drafting, and an \emph{unpinned region}, which contains the remaining KV cache blocks (\fig{fig:design_retention}(a)). Both regions are released when the turn ends, but \emph{pinning} gives the pinned blocks lower allocation priority: requests that need new blocks receive unpinned blocks first, so the pinned blocks are more likely to remain resident until the next turn. \proposed applies this priority across all tasks rather than within each task, allocating unpinned free blocks in least recently used (LRU) order regardless of the releasing task (\fig{fig:design_retention}(b) and (c)).

\subsection{Scheduling and Memory Reclamation}
\label{sect:design_queue}

To keep \specmode mode opportunistic, \proposed prioritizes \normalmode mode via three mechanisms: \emph{request admission}, \emph{block allocation} for running requests, and \emph{restoration}.

{\bf Request admission.}
When a request arrives, \proposed checks whether the restore queue is empty and how much of the request's prefix KV cache remains on the GPU (\algo{alg:design_admission}). If the restore queue is empty, as it stays whenever GPU memory suffices for all requests, \proposed admits the request to \normalmode mode when GPU memory can hold its missing prefix KV cache and new input tokens, restoring the missing prefix KV cache from CPU memory first (lines~\ref{line:arrive_normal}--\ref{line:arrive_normal_action}). When the queue is nonempty, only a full-hit request, which needs no restoration and requires new blocks only for its new input tokens (\sect{sect:motiv_fullhit}), can bypass it: \proposed admits the request to \normalmode mode through \fullhitadm when memory is available for these tokens (lines~\ref{line:arrive_fullhit}--\ref{line:arrive_fullhit_action}).

Requests that cannot enter \normalmode mode join the restore queue, which \proposed keeps in \emph{turn-arrival order} (i.e., FCFS in the arrival order of current-turn requests). Such a request must wait until GPU memory can hold its full KV cache, and full-hit requests that repeatedly bypass the queue can prolong this wait. The key idea of \proposed is to let requests in the queue still make progress in \specmode mode, which requires only a request's pinned region (\sect{sect:design_retention}) and current-turn KV cache to reside on the GPU. A request can draft with its pinned region directly if the region is still intact when the request arrives (lines~\ref{line:arrive_spec_hit}--\ref{line:arrive_spec_hit_action}). If some pinned blocks have been overwritten, the request must first reload their KV cache (the \emph{missing pinned KV cache}) from CPU memory into unpinned free blocks (lines~\ref{line:arrive_spec_reload}--\ref{line:arrive_spec_reload_action}). In both cases, the request enters \specmode mode only if its new input tokens also fit in GPU memory and the speculation gate admits it (\sect{sect:design_gate}). Otherwise, it remains waiting in the restore queue.

\label{sect:design_reclaim}
{\bf Block allocation for running requests.}
As running requests generate tokens, \proposed obtains the additional KV cache blocks they need from the four sources listed in \tab{tab:design_reclaim}, trying levels 1 to 4 in order and moving on only when the current one runs out (\algo{alg:design_admission}, lines~\ref{line:growth_loop}--\ref{line:growth_return}). The levels are ordered by the cost of giving up their blocks: levels 1 and 2 contain blocks that no running request needs, whereas levels 3 and 4 reclaim blocks from running requests. Level 1 consists of unpinned free blocks, which \proposed allocates in LRU order. These include the \emph{unpinned prefix blocks} of running \specmode-mode requests, which hold the part of a request's prefix KV cache outside its pinned region. \proposed leaves these blocks in the free block pool, where other requests can use them while the \specmode-mode request runs, because the request drafts with only its pinned region and current-turn KV cache and fetches any missing prefix KV cache for prefill and verification (\sect{sect:design_verify}).

Once level-1 blocks are exhausted, level 2 reclaims pinned blocks from idle tasks {in reverse arrival order of their previous turns}. Reclaiming even one block of a task's pinned region leaves the region incomplete, so the task can no longer draft in \specmode mode until it reloads the missing pinned KV cache from CPU memory (\algo{alg:design_admission}, line~\ref{line:arrive_spec_reload}). \proposed therefore unpins the region's remaining blocks, moving them to level 1 so that they are allocated before another task's pinned region is reclaimed, which confines the loss to one task instead of breaking the pinned regions of several tasks.

If the first two levels cannot supply enough blocks, \proposed reclaims blocks from running requests, starting with \specmode-mode requests because \normalmode mode has priority. Level 3 \emph{preempts} these requests in reverse turn-arrival order (most recent arrival first), so that requests that arrived earlier keep running. A preempted request discards its unverified draft tokens, releases its KV cache blocks, and becomes a waiting request in the restore queue. If more blocks are needed, level 4 \emph{demotes} \normalmode-mode requests in the same order. A demoted request releases only its unpinned prefix blocks and joins the restore queue, where it can run in \specmode mode with its retained pinned region and current-turn KV cache if the speculation gate admits it.

\begin{table}[t]
\centering
\caption{GPU memory allocation priorities. Checkmarks indicate the block sources available to each operation: allocation for running requests and restoration to \normalmode mode.}
\label{tab:design_reclaim}
\small
\setlength{\tabcolsep}{4pt}
\begin{tabular}{@{}clcc@{}}
\toprule
Level & Block source & Allocation & Restore \\
\midrule
1 & Unpinned free blocks & \checkmark & \checkmark \\
2 & Idle pinned regions & \checkmark & \checkmark \\
3 & Running \specmode-mode requests & \checkmark & \\
4 & Running \normalmode-mode requests & \checkmark & \\
\bottomrule
\end{tabular}
\end{table}

\algrenewcommand{\algorithmiccomment}[1]{\hfill{\color{gray}$\triangleright$~#1}}

\begingroup
\algtext*{EndIf}
\algtext*{EndFor}
\algtext*{EndProcedure}

\begin{algorithm}[t!]
\footnotesize
\caption{Request admission and block allocation}
\label{alg:design_admission}
\begin{algorithmic}[1]
\Procedure{AdmitRequest}{arriving request $r$, restore queue $Q$}
    \If{$Q=\emptyset$ and missing prefix KV cache and new input fit} \label{line:arrive_normal}
        \State Restore missing prefix KV cache \Comment{empty restore queue}
        \State Admit $r$ to \normalmode mode \label{line:arrive_normal_action}
        \State \Return
    \EndIf
    \If{full hit and new input fits} \label{line:arrive_fullhit}
        \State Admit $r$ to \normalmode mode \label{line:arrive_fullhit_action} \Comment{full-hit admission}
        \State \Return
    \EndIf
    \State Enqueue $r$ in $Q$ as waiting \label{line:arrive_enqueue} \Comment{$r$ awaits restoration (\algo{alg:design_restoration})}
    \If{pinned region intact and new input fits} \label{line:arrive_spec_hit}
        \If{speculation gate admits $r$}
            \State Admit $r$ to \specmode mode \label{line:arrive_spec_hit_action} \Comment{pinned region reused}
        \EndIf
    \ElsIf{missing pinned KV cache and new input fit} \label{line:arrive_spec_reload}
        \If{speculation gate admits $r$}
            \State Reload missing pinned KV cache
            \State Admit $r$ to \specmode mode \label{line:arrive_spec_reload_action} \Comment{pinned region reloaded}
        \EndIf
    \EndIf
\EndProcedure

\Statex
\Procedure{AllocateForGrowth}{number of blocks needed $b$}
    \For{priority level $\ell=1$ to $4$ (\tab{tab:design_reclaim})} \label{line:growth_loop}
        \State Acquire up to $b$ blocks from level $\ell$
        \State $b\gets b-\text{acquired blocks}$
        \If{$b=0$}
            \State \Return \label{line:growth_return} \Comment{no more blocks needed}
        \EndIf
    \EndFor
\EndProcedure
\end{algorithmic}
\end{algorithm}
\endgroup

\begingroup
\algtext*{EndIf}
\algtext*{EndFor}
\algtext*{EndWhile}

\begin{algorithm}[t!]
\footnotesize
\caption{Restoration from the restore queue}
\label{alg:design_restoration}
\begin{algorithmic}[1]
\State \textbf{Input:} Restore queue $Q$ (turn-arrival order)
\While{$Q \neq \emptyset$}
    \State $r \gets \operatorname{head}(Q)$ \label{line:restoration_head} \Comment{head of the restore queue}
    \If{missing prefix KV cache and new input fit in levels 1--2} \label{line:restoration_capacity}
        \State Restore missing prefix KV cache; admit $r$ to \normalmode mode \label{line:restoration_normal}
        \State Dequeue $r$
    \Else
        \State \textbf{break} \label{line:restoration_stop} \Comment{head of the restore queue is blocked}
    \EndIf
\EndWhile
\ForAll{waiting requests $r$ in $Q$ (turn-arrival order)}
    \If{missing pinned KV cache fits in level 1 and new input fits} \label{line:restoration_spec_condition}
        \If{speculation gate admits $r$}
            \State Reload missing pinned KV cache, if any
            \State Admit $r$ to \specmode mode \label{line:restoration_spec_admit} \Comment{pinned region reloaded}
        \EndIf
    \EndIf
\EndFor
\end{algorithmic}
\end{algorithm}
\endgroup

{\bf Restoration.} Whenever level-1 or level-2 blocks become available, \proposed restores requests from the restore queue in turn-arrival order, loading each request's missing prefix KV cache from CPU memory so that it can run in \normalmode mode with its full KV cache on the GPU (\algo{alg:design_restoration}). Starting from the head of the queue, it restores one request at a time as long as the request's missing prefix KV cache and new input tokens fit in these blocks. When the head request does not fit, restoration stops (line~\ref{line:restoration_stop}), and no later request is restored ahead of it even if that request would fit, preserving turn-arrival order. A head request running in \specmode mode has its missing prefix KV cache restored and its unverified draft tokens verified in one verification step before moving to \normalmode mode. Unlike block allocation, restoration does not use level-3 or level-4 blocks (\tab{tab:design_reclaim}): preempting \specmode-mode requests would interrupt the very requests awaiting restoration, discarding their unverified draft tokens and forcing them to reload their pinned KV cache, and demoting a \normalmode-mode request would merely swap one \normalmode-mode request for another, as the demoted request would then await restoration.

After restoration, \proposed considers waiting requests in turn-arrival order and admits a request to \specmode mode, reloading its missing pinned KV cache if any, when that KV cache fits in the remaining unpinned free blocks, its new input tokens fit, and the speculation gate admits it (lines~\ref{line:restoration_spec_condition}--\ref{line:restoration_spec_admit}).

\subsection{Opportunistic \specmode Mode}
\label{sect:design_verify}

In \specmode mode, a request first prefills its new input tokens and then repeats \emph{speculation rounds}, each consisting of $m$ drafting steps followed by one verification ($m$ is configurable). \proposed batches prefill, drafting, and verification with \normalmode-mode decoding in the same forward pass.

\textbf{Drafting.}
A \specmode-mode request drafts one token per decoding step, attending only to its pinned region and current-turn KV cache. Its draft tokens join the tokens that \normalmode-mode requests decode in the same step, so drafting uses the linear-layer compute capacity that small batches leave unused while adding little attention work (Sections~\ref{sect:motiv_specdec} and~\ref{sect:eval_breakdown}).

\begin{figure}[t]
    \centering
    \includegraphics[width=0.95\columnwidth]{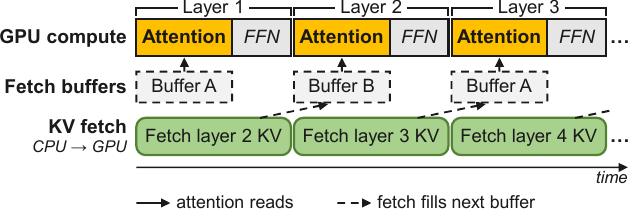}
    \caption{
    Layer-wise full-context attention in \proposed.
    While attention for layer $l$ reads from one fetch buffer, the fetch kernel loads the missing prefix KV cache of layer $l+1$ into the other.
    }
    \label{fig:design_verify}
\end{figure}

\textbf{Full-context attention.}
Prefill and verification in \specmode mode require the request's full KV cache: new input tokens, such as the latest observation, must attend to the entire preceding context to compute their KV cache correctly, and verification needs full-context attention to determine which draft tokens to accept. Because part of the prefix KV cache is missing from the GPU, \proposed reads the GPU-resident KV cache blocks in place and fetches only the missing prefix KV cache from CPU memory, one layer at a time (\fig{fig:design_verify}).

To hold the fetched prefix KV cache, \proposed temporarily borrows KV cache blocks from levels~1--2 and uses their memory as two \emph{fetch buffers}. While attention reads the current layer's fetched prefix KV cache from one buffer, a fetch kernel loads the next layer's missing prefix KV cache into the other (\fig{fig:design_verify}). Alternating the two buffers across layers, a form of double buffering, overlaps CPU--GPU transfers with computation and requires space for only two layers of missing prefix KV cache.
If levels~1--2 cannot supply enough blocks, \proposed waits for other \specmode-mode requests to release their fetch buffers when these suffice, and otherwise preempts later-arriving \specmode-mode requests (level 3).

\textbf{Speculation gate.} \label{sect:design_gate}
A speculation round lets a request in the restore queue run ahead, but it also lengthens the decoding steps that the request shares with other requests.
\proposed therefore uses a heuristic \emph{speculation gate} that admits a speculation round only if its expected benefit outweighs the latency it adds.
The benefit comes from the draft tokens that verification accepts: each accepted token is an output token that the request no longer needs to generate in a \normalmode-mode decoding step after restoration.
These tokens also benefit other requests, because their drafting steps attended only to the request's pinned region and current-turn KV cache, whereas a \normalmode-mode decoding step would attend to the full KV cache and lengthen the shared decoding step more.
If the current turn completes within the round, the request also needs no restoration in this turn and saves the rest of its wait in the restore queue.
The added latency comes from rejected draft tokens, whose drafting attention replaces no \normalmode-mode decoding step and is thus pure overhead, and from verification, which adds full-context attention and the fetch of the missing prefix KV cache to a shared decoding step.

To quantify these terms, \proposed predicts the number of accepted draft tokens from the acceptance rate of earlier speculation rounds and estimates the latencies of \normalmode-mode decoding, drafting, and verification with regression models fitted to step latencies profiled offline.
For the wait saved by completing the turn, it combines the request's position in the restore queue with a runtime estimate of the probability that the turn completes within the round.
\proposed evaluates the gate before each speculation round, that is, when it first considers a request for \specmode mode and after each verification.
If the gate rejects the next speculation round, the request stops drafting, releases its KV cache blocks, and becomes a waiting request in the restore queue.
With the high CPU--GPU bandwidth of NVLink-C2C, the gate admits nearly every round in our experiments, whereas under PCIe~5.0~x16 bandwidth, slower transfers lengthen verification and the gate rejects more rounds (\sect{sect:ablation}).

\section{Implementation}
\label{sect:implementation}

We implement \proposed on vLLM~\cite{vllm} v0.18 with LMCache~\cite{lmcache} v0.4.2, assisted by AI coding agents~\cite{claudecode,codex}. We extend vLLM's scheduling loop to handle request admission, block allocation, and restoration. vLLM tracks block use with a reference count and returns a block to the free block pool when its count reaches zero. \proposed implements pinning by holding a reference to each block of a pinned region, so that vLLM does not allocate it along with unpinned free blocks, and releases these references when it unpins the region or reclaims it at level 2 (\sect{sect:design_queue}).

\proposed runs \normalmode-mode and \specmode-mode requests in the same forward pass and controls which KV cache each request reads through its attention metadata. The attention kernel reads the KV cache blocks listed in each request's block table. For the drafting steps of a \specmode-mode request, \proposed therefore builds a block table that lists only the request's pinned and current-turn KV cache blocks.

Full-context attention in \specmode mode reads the KV cache in two layouts: the GPU-resident KV cache stays in the request's own KV cache blocks, each storing the KV cache of its tokens for all layers, whereas the missing prefix KV cache is fetched from CPU memory into a fetch buffer (\sect{sect:design_verify}), which holds only one layer's KV cache even though it is allocated from KV cache blocks. \proposed therefore issues separate attention calls for the two in the same forward pass and merges their outputs, which yields the same result as one attention call over the full context~\cite{flashinfer, hydragen}.

LMCache stores the KV cache in CPU memory as chunks, each covering a consecutive range of tokens, so the missing prefix KV cache can span several chunks. Loading it with ordinary memory copies would require a CPU-to-GPU copy per chunk per layer, and launching so many copies incurs significant overhead. \proposed instead launches a single custom fetch kernel per layer, which reads the chunks directly from CPU memory into the fetch buffer on a separate CUDA stream to overlap fetches with computation. To further reduce launch overhead, \proposed captures each verification step's forward pass and its per-layer fetch kernels in a CUDA graph.

\section{Evaluation}
\label{sect:evaluation}

\subsection{Methodology}
\label{sect:eval_method}

{\bf Hardware.} We run our experiments on an NVIDIA GH200~\cite{gh200} superchip, which connects an H100 GPU with 96~GB of HBM3 to a Grace CPU with 480~GB of LPDDR5X memory over NVLink-C2C (up to 450~GB/s per direction).

{\bf Systems.}
We compare \proposed with three baselines.
\begin{itemize}
    \item {\bf \stock} runs vLLM~\cite{vllm}, a widely used open-source serving engine, with its default FCFS admission and prefix caching. It uses LMCache~\cite{lmcache} as its KV cache backend in CPU memory, from which a next-turn request restores its missing prefix KV cache.

    \item {\bf \frfcfs} (full-hit-first FCFS) adds \fullhitadm to \stock, letting \fullhitreqs bypass waiting requests.

    \item {\bf \continuum}~\cite{continuum} retains a task's full KV cache in GPU memory for a time-to-live (TTL) after each turn. We implement it on top of \stock by porting the scheduling policy and TTL estimator from its open-source implementation~\cite{continuum-opensource} and paper, and we additionally back up the KV cache in CPU memory for restoration.
    \end{itemize}

For segment-based selection, \proposed pins the system prompt and task segments along with the $R$ most recent output segments and the $B$ most recent observation segments (\sect{sect:design_retention}), where we use $(R, B)=(4, 2)$ for Seed-OSS-36B and $(4, 1)$ for K2-Horizon-7B. Each speculation round consists of $m=20$ drafting steps (\sect{sect:design_verify}).

{\bf Workloads.} We evaluate two models on benchmarks from different agent domains: Seed-OSS-36B~\cite{seedoss} on SWE-bench Lite~\cite{swe} with mini-swe-agent v2.2.8, and K2-Horizon-7B~\cite{k2horizon} on BrowseComp-Plus~\cite{browsecompplus} with a runner based on the benchmark's official search agent. For each benchmark, we divide the tasks into three equal-sized groups by final context length: long (L), medium (M), and short (S). Tasks arrive at a fixed \emph{task-arrival interval}, and we interleave the arrivals from the three groups to keep the workload composition consistent over time. \tab{tab:eval_workloads} summarizes the two workloads.

{\bf Trace replay.}
In agent serving, each LLM output determines the next tool call and thus the next observation, so two systems that generate different tokens for the same task end up serving different workloads. Even with fixed sampling seeds, generated tokens can differ across systems, because the systems form different batches and GPU kernels can sum floating-point values in a batch-size-dependent order~\cite{defeating_nondeterminism}. We therefore record a trace of each task, containing the input and output tokens of each LLM request and the latency of the subsequent tool execution, and replay it on every system.

For standard decoding, we replace the sampled token of each decoding step with the next recorded token. In \specmode mode, the generated tokens must likewise stay identical, yet the number of draft tokens that verification accepts must still be reproduced. Each drafting step therefore takes the next recorded token $x$ as its draft token and computes the probability $q(x)$ that the model proposes $x$ with the partial KV cache. Verification runs its forward pass on these tokens with the full KV cache, accepts each draft token with probability $\min(1, q(x)/p(x))$, where $p(x)$ is the sampling probability of $x$ recorded in the trace, and truncates the KV cache to the accepted tokens. Since $x$ was sampled from $p$, it is drafted and accepted with probability $\min(p(x), q(x))$, as under the standard acceptance rule of speculative decoding~\cite{leviathan_specdec}. All systems thus generate the same output tokens for each task and serve the same workload, enabling a fair comparison.

\begin{table}[t]
\centering
\caption{Workload characteristics: final context length (Ctx.; includes the last turn's output) and turns, averaged over tasks, and output tokens (Out.), averaged over turns. SWE-bench Lite has 48 tasks (2,213 turns); BrowseComp-Plus has 24 (578 turns).}
\label{tab:eval_workloads}
\small
\setlength{\tabcolsep}{3pt}
\begin{tabular*}{\columnwidth}{@{\extracolsep{\fill}}lrrrrrr@{}}
\toprule
& \multicolumn{3}{c}{\textbf{Seed-OSS-36B}} & \multicolumn{3}{c}{\textbf{K2-Horizon-7B}} \\
& \multicolumn{3}{c}{SWE-bench Lite} & \multicolumn{3}{c}{BrowseComp-Plus} \\
\cmidrule(lr){2-4}\cmidrule(l){5-7}
Group
    & \shortstack[r]{Ctx.}
    & \shortstack[r]{Turns}
    & \shortstack[r]{Out.}
    & \shortstack[r]{Ctx.}
    & \shortstack[r]{Turns}
    & \shortstack[r]{Out.} \\
\midrule
L   & 44.2K & 67.9 & 477 & 330.3K & 37.2 & 3,436 \\
M   & 25.4K & 47.1 & 351 & 206.3K & 26.2 & 2,541 \\
S   & 12.7K & 23.3 & 308 & 69.1K  & 8.8  & 1,472 \\
All & 27.4K & 46.1 & 406 & 201.9K & 24.1 & 2,873 \\
\bottomrule
\end{tabular*}
\end{table}

\begin{figure*}[t]
    \centering
    \includegraphics[width=1.0\linewidth]{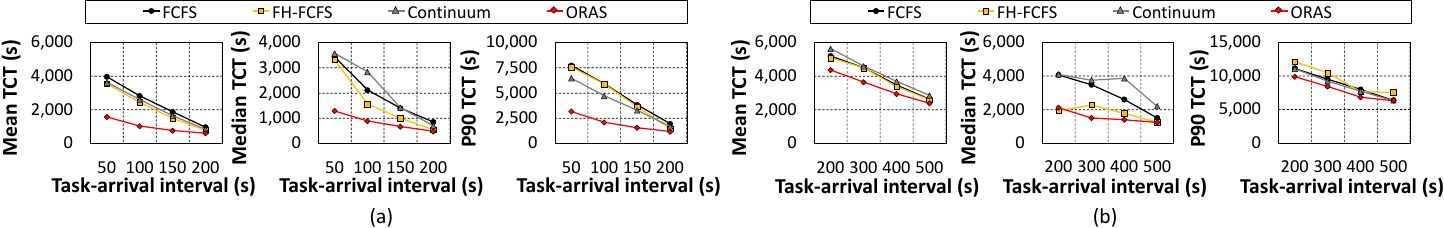}
    \caption{Mean, median, and P90 task completion time (TCT) across task-arrival intervals for (a) Seed-OSS-36B and (b) K2-Horizon-7B.}
    \label{fig:eval_main}
\end{figure*}

\subsection{End-to-End Performance}
\label{sect:eval_main}

\fig{fig:eval_main} compares the mean, median, and 90th-percentile (P90) task completion time (TCT) of the four systems across task-arrival intervals, where a shorter interval corresponds to a heavier load. \proposed achieves the lowest mean TCT at every load for both models, reducing it by up to {2.73}$\times$ on Seed-OSS-36B and {1.23}$\times$ on K2-Horizon-7B compared with \stock, and by up to {2.52}$\times$ and {1.29}$\times$, respectively, compared with \continuum. \frfcfs also reduces the mean TCT relative to \stock on Seed-OSS-36B, by up to {1.26}$\times$, but performs on par with \stock on K2-Horizon-7B. Both \proposed and \frfcfs improve less on K2-Horizon-7B, where batching is less effective: its longer contexts (\tab{tab:eval_workloads}) make attention account for a larger fraction of the decoding step latency and linear layers a smaller one, so the step latency grows faster with batch size (\fig{fig:ffn_latency}). The longer contexts also make verification more expensive for \proposed, because each verification fetches a larger missing prefix KV cache.

\proposed also achieves the lowest P90 TCT at {nearly} every load, and the lowest median TCT at every load except the heaviest one on K2-Horizon-7B, where \frfcfs achieves the lowest. \frfcfs, however, is far less robust: although it lowers the median TCT relative to \stock, it barely improves the P90 TCT at most loads and even raises it by up to {18.5}\% on K2-Horizon-7B. This is because a request from an L task needs many free blocks and thus often remains the HoL request while \fullhitreqs bypass it. For example, at task-arrival intervals of 100~s (Seed-OSS-36B) and 300~s (K2-Horizon-7B), \frfcfs lowers the mean TCT of S tasks by {1.91}$\times$ and {1.50}$\times$ relative to \stock but raises that of L tasks by {8.4}\% and {12.7}\%. \proposed instead lets such a request draft in \specmode mode while it awaits restoration, lowering the mean TCT of both groups relative to \stock: by {3.33}$\times$ and {1.96}$\times$ for S tasks and by {2.38}$\times$ and {1.17}$\times$ for L tasks.

\subsection{Performance Analysis}
\label{sect:eval_breakdown}
\begin{figure}[t]
    \centering
    \includegraphics[width=0.85\columnwidth]{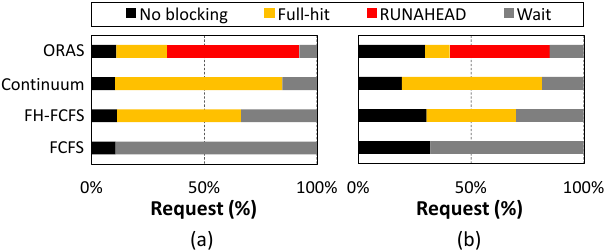}
    \caption{Requests by admission decision upon arrival for (a) Seed-OSS-36B and (b) K2-Horizon-7B at task-arrival intervals of 100 and 300~s. \emph{No blocking}: admitted directly, as no earlier request awaits admission or restoration. \emph{Full-hit}: admitted via \fullhitadm (\frfcfs, \proposed) or a retained KV cache (\continuum). \emph{RUNAHEAD}: admitted to \specmode mode. \emph{Wait}: not admitted.}
    \label{fig:eval_admission}
\end{figure}

\begin{figure}[t]
    \centering
    \includegraphics[width=0.85\columnwidth]{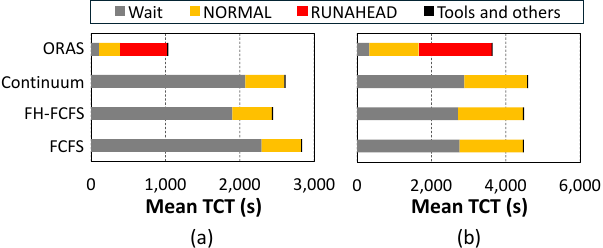}
    \caption{Mean TCT broken down by the time a task's requests spend in each state for (a) Seed-OSS-36B and (b) K2-Horizon-7B at the loads of \fig{fig:eval_admission}. \emph{Wait}: running in neither mode. \emph{NORMAL}, \emph{RUNAHEAD}: running in that mode. \emph{Tools and others}: time between consecutive requests of a task, mainly tool execution.
    }
    \label{fig:eval_breakdown}
\end{figure}

To explain the results in \sect{sect:eval_main}, we first classify the requests of each system by the admission decision upon their arrival (\fig{fig:eval_admission}). Under \stock, a request is admitted upon arrival only if no earlier request awaits admission and free GPU memory can hold its missing prefix KV cache and new input tokens (\emph{No blocking}); otherwise, it waits (\emph{Wait}), as 89.3\% and 68.1\% of the requests do on Seed-OSS-36B and K2-Horizon-7B.
\frfcfs additionally lets \fullhitreqs bypass the HoL request, and \continuum admits requests whose KV caches it still retains in GPU memory (\emph{Full-hit}), so fewer requests wait under both systems.
\proposed further admits partial-hit requests to \specmode mode, leaving only 7.8\% and {15.2}\% of the requests waiting, the fewest of the four systems. For over 98\% of \specmode-mode admissions, the pinned region is still intact, so the request starts drafting without reloading it. \proposed admits fewer \fullhitreqs than \frfcfs because its \specmode-mode requests consume unpinned blocks holding idle tasks' prefix KV caches.

\fig{fig:eval_breakdown} breaks down the mean TCT by the time requests spend in each state. Under \stock, waiting accounts for 80.7\% of TCT on Seed-OSS-36B and 61.3\% on K2-Horizon-7B. Under \frfcfs and \continuum, fewer requests wait upon arrival (\fig{fig:eval_admission}), but later requests keep bypassing the waiting ones and delaying their restoration, so waiting still accounts for a similar share of TCT. \proposed reduces this share to 10.6\% and {9.2}\%, as requests that would otherwise wait run in \specmode mode until restored. \specmode mode accounts for 60.3\% and {53.8}\% of TCT, and requests make progress during this time: verification accepts 56.5\% and 59.1\% of the draft tokens, and requests generate 51.2\% and 38.7\% of their output tokens in \specmode mode. Requests thus spend less time in \normalmode mode than under the baselines.


\begin{figure}[t]
    \centering
    \includegraphics[width=0.85\columnwidth]{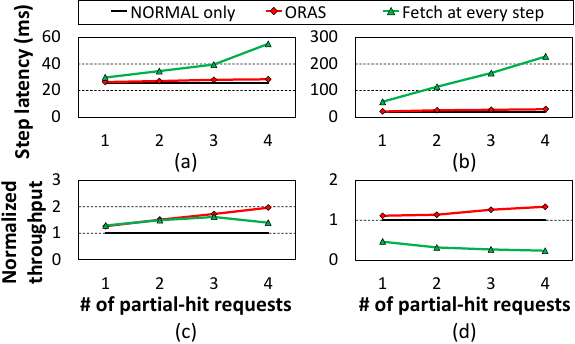}
    \caption{Decoding step latency (a, b) and throughput (c, d) as one to four partial-hit requests join a batch of two \normalmode-mode requests (\emph{NORMAL only}) for Seed-OSS-36B (a, c) and K2-Horizon-7B (b, d). The added requests run in \specmode mode (\proposed) or fetch their missing prefix KV caches every step (\emph{Fetch at every step}). Throughput is normalized to \emph{NORMAL only}. At the loads of \fig{fig:eval_admission}, 4.7 and 3.3 requests run in \specmode mode on average.}
    \label{fig:eval_cost}
\end{figure}

{\bf Cost of \specmode mode.}
Drafting and verification share decoding steps with \normalmode-mode requests and thus lengthen these steps. This cost is limited because drafting attends only to the pinned region and current-turn KV cache, and each request fetches its missing prefix KV cache only once per speculation round. To quantify it, we add one to four partial-hit requests in \specmode mode to a batch of two \normalmode-mode requests and measure the decoding step latency averaged over a speculation round (\fig{fig:eval_cost}(a, b)). The number of \normalmode-mode requests and the context lengths are averages under \proposed at the loads of \fig{fig:eval_admission}. Without the added requests (\emph{NORMAL only}), a decoding step takes 25.7~ms (Seed-OSS-36B) and 17.4~ms (K2-Horizon-7B), and one to four added requests lengthen it by 0.6--2.7~ms and 3.0--11.5~ms, respectively. The increase is larger for K2-Horizon-7B because attention accounts for a larger fraction of its step latency (\fig{fig:ffn_latency}) and its longer contexts enlarge the KV caches that drafting and verification read.

In an alternative to \specmode mode (\emph{Fetch at every step}), the added requests fetch their missing prefix KV caches at every step to decode with their full contexts. With four added requests, this alternative increases the step latency over \emph{NORMAL only} by {29.5}~ms (Seed-OSS-36B) and {211.1}~ms (K2-Horizon-7B), since the KV cache fetched at every step grows with the number of requests. We compare throughput using the average acceptance rates at the loads of \fig{fig:eval_admission}, because \proposed discards rejected draft tokens and a \specmode-mode request thus generates less than one output token per step. With four added requests, \proposed still achieves {1.4}$\times$ (Seed-OSS-36B) and {5.9}$\times$ (K2-Horizon-7B) higher throughput than \emph{Fetch at every step} (\fig{fig:eval_cost}(c, d)).

\subsection{Opportunistic vs. Always-On \specmode}
\label{sect:eval_alwaysdraft}
\begin{figure}[t]
    \centering
    \includegraphics[width=0.85\columnwidth]{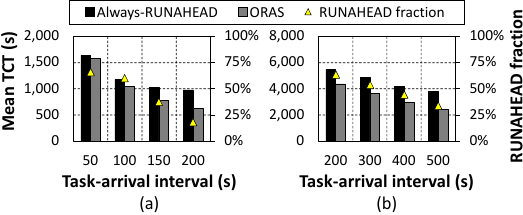}
    \caption{Mean TCT of \alwaysdraft and \proposed (bars, left axis) and the \specmode-mode fraction of TCT under \proposed (triangles, right axis) for (a) Seed-OSS-36B and (b) K2-Horizon-7B. \alwaysdraft runs every request in \specmode mode.}
    \label{fig:eval_alwaysdraft}
\end{figure}

\proposed uses \specmode mode only opportunistically, while a request awaits the restoration of its full KV cache, and it promotes the request to \normalmode mode once enough GPU memory becomes available (\sect{sect:design_queue}). Prior work, in contrast, uses partial-KV speculative decoding as the decoding method itself, to reduce KV cache reads~\cite{sparsespec, triforce} or to decode with a compressed KV cache~\cite{vericache} (\sect{sect:bg_specdec}). To evaluate the benefit of prioritizing \normalmode mode, we compare \proposed with \alwaysdraft, a variant of \proposed that follows this alternative and runs every request in \specmode mode with the same drafting and verification mechanisms, including pinned regions and layer-wise fetching of the missing prefix KV cache. Since each request keeps only a partial KV cache in GPU memory, more requests can run concurrently, but no request runs in \normalmode mode, even when GPU memory could hold its full KV cache.

\fig{fig:eval_alwaysdraft} shows the mean TCT of the two systems across loads. At the lightest load (i.e., the longest task-arrival interval), \proposed reduces the mean TCT by {36.2}\% and {36.8}\% compared with \alwaysdraft on Seed-OSS-36B and K2-Horizon-7B, respectively. This is because a request whose full KV cache fits in GPU memory generates one token per decoding step in \normalmode mode but needs more than one step per token in \specmode mode, since verification takes a step of its own and rejects some draft tokens. As the load increases, more requests enter the restore queue and run in \specmode mode, holding blocks that restoration cannot use, since it allocates only level-1 and level-2 blocks and never reclaims blocks from running \specmode-mode requests (\tab{tab:design_reclaim}). Requests are thus restored less often and spend more of their time in \specmode mode (triangles in \fig{fig:eval_alwaysdraft}), so the mean TCT of \proposed approaches that of \alwaysdraft. By prioritizing \normalmode mode, \proposed avoids the overhead of speculation whenever a request can decode with its full KV cache.

\subsection{KV Cache Utilization}
\label{sect:eval_kv}
\begin{figure}[t]
    \centering
    \includegraphics[width=0.85\columnwidth]{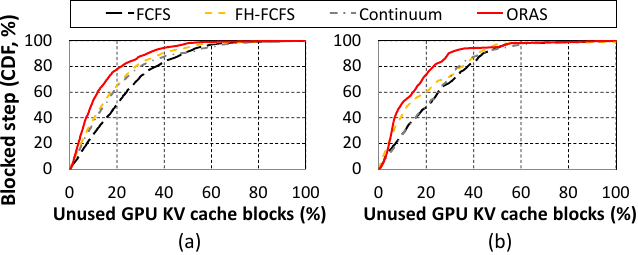}
    \caption{CDF of the fraction of unused GPU KV cache blocks during blocked steps for (a) Seed-OSS-36B and (b) K2-Horizon-7B at task-arrival intervals of 150~s and 400~s.}
    \label{fig:eval_kv}
\end{figure}
\fig{fig:eval_kv} shows the fraction of unused GPU KV cache blocks during blocked steps, measured as in \fig{fig:memory_util}. For \proposed, we count a step as blocked whenever the restore queue is nonempty, even if the queued requests are running in \specmode mode, since they still await restoration. Under \stock, at least 20\% of the blocks remain unused in {49.5}\% and {51.6}\% of the blocked steps for Seed-OSS-36B and K2-Horizon-7B, respectively. \proposed reduces these fractions to {22.4}\% and {26.5}\%, because requests in the restore queue use the otherwise unused blocks to draft in \specmode mode.

\subsection{PCIe and Speculation Gate}
\label{sect:ablation}

\begin{figure}[t]
    \centering
    \includegraphics[width=0.85\columnwidth]{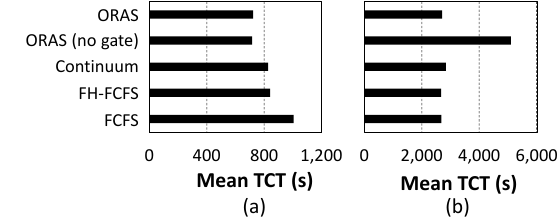}
    \caption{Mean TCT under PCIe bandwidth for (a) Seed-OSS-36B and (b) K2-Horizon-7B at task-arrival intervals of 200~s and 500~s.}
    \label{fig:eval_pcie}
\end{figure}

We also evaluate \proposed with PCIe~5.0~x16 bandwidth, about one-seventh that of NVLink-C2C (\sect{sect:bg_interconnect}), which we emulate by making every CPU--GPU KV cache transfer take $7\times$ longer. Verification then takes longer to fetch the missing prefix KV cache, so the speculation gate, which admits nearly every round over NVLink-C2C, starts to reject rounds. \fig{fig:eval_pcie} compares \proposed with the baselines and with \nogate, which admits every round. On K2-Horizon-7B, where verification fetches a far larger missing prefix KV cache (\tab{tab:eval_workloads}), \nogate increases the mean TCT by {91}\% over both \stock and \frfcfs, whereas the gate keeps \proposed within {0.8}\% of \stock and {1.0}\% of \frfcfs. On Seed-OSS-36B, speculation remains beneficial, and \proposed reduces the mean TCT by {28.1}\% and {14.0}\% compared with \stock and \frfcfs, respectively; its mean TCT is {1.0}\% higher than that of \nogate, because the gate decides based on estimates and can thus reject a beneficial round. The gate thus lets \proposed retain the benefit of speculation when the available CPU--GPU bandwidth can fetch the missing prefix KV cache fast enough, and stay close to \frfcfs when it cannot.

\subsection{\specmode with Speculative Decoding}

Conventional speculative decoding accelerates token generation by drafting with a cheaper model~\cite{leviathan_specdec,chen_specdec}. \proposed instead uses speculative decoding to let requests make progress, but only opportunistically, when their full KV caches do not fit in GPU memory: a \specmode-mode request drafts with the same model on its partial KV cache and shares forward passes with \normalmode-mode requests, so \proposed needs neither a separate draft model nor its KV cache.

\proposed can thus be naturally combined with conventional speculative decoding, in which a cheaper external model proposes candidate tokens. A \normalmode-mode request would verify these candidates with its full KV cache, as in conventional speculative decoding. A \specmode-mode request would instead verify them with its partial KV cache in place of each drafting step and accumulate the accepted candidates into a draft sequence, which \proposed then verifies against the full KV cache. This two-stage verification is a form of hierarchical speculative decoding, as in TriForce~\cite{triforce}.

\section{Related Work}
\label{sect:related_work}

{\bf Agent serving.}
Recent agent serving systems improve KV cache reuse and request scheduling across turns.
Continuum~\cite{continuum} retains a task's full KV cache in GPU memory for a TTL after each turn and schedules requests in task-arrival order.
ThunderAgent~\cite{thunderagent} uses program-aware scheduling to reduce KV cache recomputation and GPU memory contention.
InferCept~\cite{infercept} manages the KV caches of requests paused for external tool calls, and KVFlow~\cite{kvflow} uses workflow information to guide KV cache eviction and prefetching. \proposed further improves GPU utilization through \fullhitadm and partial-KV speculative decoding, which let requests make progress before full KV cache restoration.

{\bf KV cache offloading.}
LLM serving systems offload KV caches to CPU memory or storage when GPU memory is insufficient~\cite{vllm,flexgen,lmcache,cachedattention}.
LMCache~\cite{lmcache} and CachedAttention~\cite{cachedattention} preserve offloaded KV caches for reuse across requests with shared prefixes, avoiding redundant prefill computation. FlexGen~\cite{flexgen}, Pie~\cite{pie}, and DirectKV~\cite{directkv} decode with KV caches in CPU memory, which they access at every decoding step. \proposed instead drafts with the GPU-resident part of the prefix KV cache and accesses the missing part in CPU memory only during periodic verification.

{\bf Partial-KV speculative decoding.}
Prior work drafts with partial KV caches and verifies the draft tokens against the full KV cache, either to reduce KV cache reads during drafting~\cite{triforce,sparsespec} or to decode with a compressed KV cache~\cite{vericache}.
SparseSpec~\cite{sparsespec} keeps the full KV caches of running requests in GPU memory and uses attention scores from verification to select which portions of the KV cache to read in subsequent drafting.
VeriCache~\cite{vericache} keeps compressed KV caches on the GPU for drafting and loads full KV caches from CPU memory to the GPU for verification, overlapping these transfers with drafting by other requests. A request thus waits unless GPU memory can hold its full KV cache at verification.
\proposed instead uses partial-KV speculative decoding to let agent requests make progress in \specmode mode while they await the restoration of their full KV caches. It fetches the missing KV cache layer by layer so that verification does not require the full KV cache on the GPU, and promotes \specmode requests to \normalmode mode once GPU memory is available.

\section{Conclusion}
\label{sect:conclusion}

We presented \proposed, an agent serving system that lets requests make progress by opportunistically exploiting the GPU memory that FCFS admission leaves unused while requests wait and the prefix KV caches that this memory often still holds. \proposed lets a request bypass earlier requests when its prefix KV cache remains fully resident. Otherwise, a waiting request enters \specmode mode, drafting tokens with its partially resident prefix KV cache and verifying them against the full KV cache in CPU memory, until \proposed restores it to \normalmode mode when GPU memory becomes available. On an NVIDIA GH200, compared with vLLM with LMCache, \proposed reduces average task completion time by up to 2.73$\times$ for Seed-OSS-36B on SWE-bench Lite and up to 1.23$\times$ for K2-Horizon-7B on BrowseComp-Plus.

\bibliographystyle{plain}
\bibliography{refs}

\end{document}